\documentclass[]{pasj02}

\usepackage{graphicx}                    
\usepackage{color}                       
\usepackage[compress]{natbib}
\usepackage{url}

\chardef\us=`\_

\newcommand{\cref}[1]{\textcolor{black}{#1}} 
\newcommand{\ccref}[1]{\textcolor{black}{#1}} 

\jyear{2026}
\Received{2026/03/06}
\Accepted{2026/03/06}

\begin{document}

\title{\cref{Investigating signatures of waves along open and closed magnetic loops in a sunspot using IRIS and EUI}}

\author{
 David~M.~\textsc{Long},\altaffilmark{1}\altemailmark\orcid{0000-0003-3137-0277}\email{david.long@dcu.ie} 
 Deborah~\textsc{Baker},\altaffilmark{2}\orcid{0000-0002-0665-2355}
 Stephanie~L.~\textsc{Yardley},\altaffilmark{3,4}\orcid{0000-0003-2802-4381}
 Marco~\textsc{Stangalini},\altaffilmark{5}\orcid{0000-0002-5365-7546}
 and 
 Andy S.~H.~\textsc{To}\altaffilmark{6}\orcid{0000-0003-0774-9084}
}

\altaffiltext{1}{Centre for Astrophysics \& Relativity, School of Physical Sciences, Dublin City University, Glasnevin Campus, Dublin, D09 V209, Ireland}
\altaffiltext{2}{University College London, Mullard Space Science Laboratory, Holmbury St. Mary, Dorking, Surrey, RH5 6NT, UK}
\altaffiltext{3}{Department of Mathematics, Physics and Electrical Engineering, Northumbria University, Ellison Place, Newcastle Upon Tyne, NE1 8ST, UK}
\altaffiltext{4}{Donostia International Physics Center (DIPC), Paseo Manuel de Lardizabal 4, 20018 San Sebastián, Spain}
\altaffiltext{5}{ASI Italian Space Agency, Via del Politecnico, s.n.c I-00133—Roma, Italy}
\altaffiltext{6}{ESTEC, European Space Agency, Keplerlaan 1, PO Box 299, NL-2200 AG Noordwijk, The Netherlands}

%

\maketitle

\begin{abstract}
Waves are ubiquitous in the solar atmosphere, and can propagate along magnetic field lines from the solar interior to the corona. As these waves interact with the interface region between the photosphere and corona, they can \cref{modify and be modified by the surrounding plasma, potentially also inducing} a ponderomotive force which \cref{can drive} fractionation of the solar plasma. \cref{However, relating spectroscopic signatures of these plasma processes with observable waves, particularly} in the interface region continues to be an area of active research. We \cref{combine} observations from the Extreme Ultraviolet Imager (EUI) onboard the \emph{Solar Orbiter} spacecraft \cref{with spectroscopic measurements from the Interface Region Imaging Spectrograph (IRIS) spacecraft to try and} identify waves propagating along magnetic loop populations emanating from a sunspot. We find that the open magnetic field loops emanating from the sunspot exhibit clear signatures of waves, along with strong spectroscopic evidence of turbulence associated with \ccref{high frequency wave enhancement}, and a bimodal distribution of Mg~II k/h ratio values, suggesting variable plasma opacity. In contrast, the closed magnetic field loops emanating from the opposite side of the sunspot exhibit no obvious signatures of \ccref{high frequency wave enhancement}. These observations indicate distinct spectroscopic differences in the plasma associated with magnetic field emerging from different parts of a sunspot, with perceptible signatures of waves in individual loop populations. This has implications for our ability to identify and characterise signatures of the ponderomotive force.
\end{abstract}


\section{Introduction}\label{s:intro}

Understanding the fractionation of plasma in the solar atmosphere is an area of active research, with much of the focus on discrepancies between the abundances of elements of high ($\geq$10~eV) and low ($<$10~eV) first ionisation potential (FIP). These differences are commonly referred to as FIP bias. Analysis of different regions of, and phenomena within the solar atmosphere have shown distinct FIP bias values, with active regions exhibiting higher FIP bias values \citep[e.g.,][]{Brooks:2015,Baker:2018,Baker:2021b,To:2021,Mihailescu:2022,Spruksta:2026}. Much of this recent analysis has been driven by the availability of systematic spectroscopic observations of the solar corona from the Extreme ultraviolet Imaging Spectrometer \citep[EIS;][]{Culhane:2007} onboard the \emph{Hinode} spacecraft \citep{Kosugi:2007}. Attempts to understand and explain these observations and behaviour have led to the development of the ponderomotive force model \citep{Laming:2004,Laming:2009,Laming:2015,Laming:2017}. Although originally developed as a hydrostatic model, it has been shown to explain observations of elemental fractionation and abundances in the dynamic solar atmosphere quite well \citep{To:2023,Murabito:2024}. Recent observational analysis has also identified the importance of resonant vs.\ non-resonant waves in this interpretation, with \citet{Mihailescu:2023} showing that resonant waves (which have a travel time from one coronal loop footpoint to the other of an integral number of wave half-periods) drive mild fractionation due to the induced ponderomotive force acting higher in the chromosphere, while non-resonant waves produce much stronger fractionation due to the ponderomotive force acting much lower in the chromosphere.

\begin{figure*}[!t]
    \centering
    \includegraphics[width=0.99\textwidth]{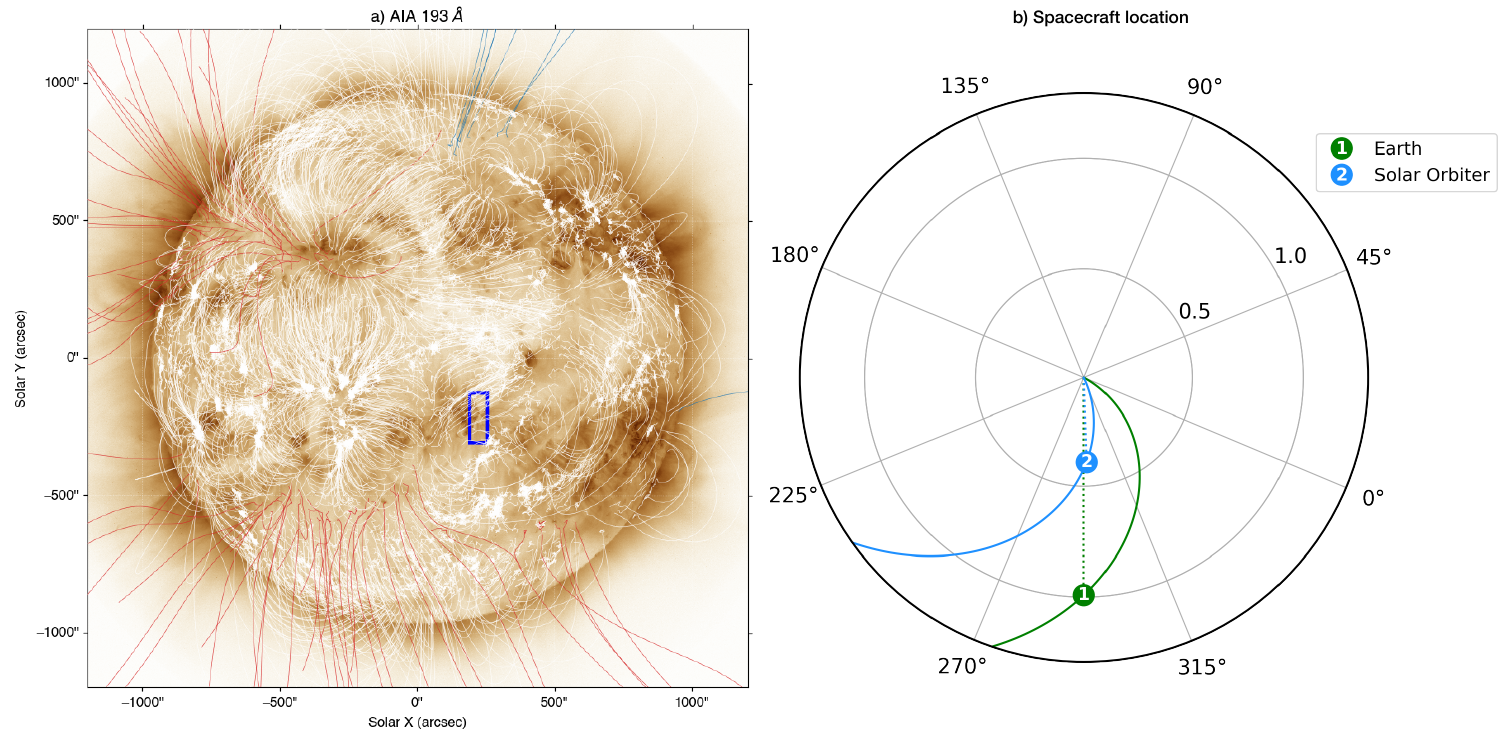}
    \caption{\cref{SDO/AIA 193~\AA\ image showing the Sun at $\sim$11:14:00~UT on 29~March~2023 with coronal magnetic field extrapolated using a Potential Field Source Surface (PFSS) model (panel~a). The blue box indicates the IRIS raster field of view. Panel~b shows the location of the \emph{Solar Orbiter} spacecraft (blue) and Earth (green) obtained using the SolarMACH tool \cite{Gieseler:2023}.\\
    Alt text: The extrapolated coronal magnetic field and IRIS raster field of view, and the location of the spacecraft used in this work.}}
    \label{fig:spacecraft_context}
\end{figure*}

Despite the myriad studies of elemental abundance and plasma fractionation in the solar corona, and how they relate to waves observed in the photosphere and chromosphere \citep[e.g.,][]{Stangalini:2021,Murabito:2021}, the \cref{implications for the fractionation of solar plasma driven by sudden changes in plasma properties and subsequent effects on how photospheric waves evolve through the} transition region remain poorly understood. Although it was not originally designed for this purpose, observations from the Interface Region Imaging Spectrometer \citep[IRIS;][]{depontieu:2014} have been used to identify signatures of plasma behaviour associated with fractionation of coronal plasma. Both \citet{Testa:2023} and \citet{Long:2024} tracked well observed active regions for several days using both IRIS and \emph{Hinode} measurements and found some correlation between increased FIP bias and small-scale plasma turbulence inferred using the IRIS$^2$ inversion technique \citep{Sainzdalda:2019}. \citet{Long:2024} also suggested that it might be possible to relate different spectral line behaviours such as an increase in line width in the Si~IV lines observed by IRIS to plasma fractionation via resonant/non-resonant waves at different heights in the solar chromosphere, building on work by \citet{Mihailescu:2023}. 

While previous work by \citet{Baker:2021b,Stangalini:2021,Murabito:2021} and \citet{Murabito:2024} found a relationship between magnetic perturbations associated with waves observed in the photosphere/chromosphere and elemental abundance in the corona, very little work has been done \cref{trying to relate} coronal waves to these fractionation signatures. Discussing observations of FIP bias in an anemone active region, \citet{Baker:2013} did suggest that the nonthermal velocity observed in the active region footpoints could be interpreted as slow-mode waves along the magnetic field, following the suggestion by \citet{Laming:2012}, but confirmation of this has been hampered by the very low cadence of available EIS observations. 
The very high spatial and temporal resolution \cref{of} the 174~\AA\ passband observed by \cref{the Extreme Ultraviolet Imager High Resolution Imager in the Extreme UltraViolet \citep[EUI HRI-EUV;][]{Rochus:2020} onboard the \emph{Solar Orbiter} \citep[\ccref{SolO;}][]{Mueller:2020} spacecraft} has enabled a significant advance in the identification and analysis of magnetohydrodynamic (MHD) waves in the solar atmosphere \citep[cf.][]{Zhong:2023,Meadowcroft:2024,Shrivastav:2025}. This includes comparing observations of MHD waves from different heights in the solar atmosphere, including waves propagating from the photosphere through to the corona \citep[e.g.,][]{Poirier:2024}. \cref{The approach of joint observing campaigns between \emph{Solar Orbiter} and other instruments including \emph{Hinode}/EIS and IRIS thus offers a tantalising opportunity to try and relate high-cadence observations of waves in the corona with fractionation signatures through the solar atmosphere.}

In this paper, we \cref{use IRIS observations to try and identify and better understand spectroscopic signatures in the chromosphere and transition region associated with waves directly observed in the corona by \emph{Solar Orbiter}/EUI.}
The observations and analysis techniques are described in Section~\ref{s:obs}. The coronal waves are identified and characterised using observations from \emph{Solar Orbiter} and magnetic field extrapolations in Section~\ref{s:waves}, with the associated spectroscopic signatures in the chromosphere \cref{and transition region} described in Section~\ref{s:IRIS}. The results of this work are then discussed, with some conclusions drawn in Section~\ref{s:disc}.

\section{Observations and Data Analysis}\label{s:obs}

\begin{figure*}[!t]
    \centering
    \includegraphics[width=0.99\textwidth]{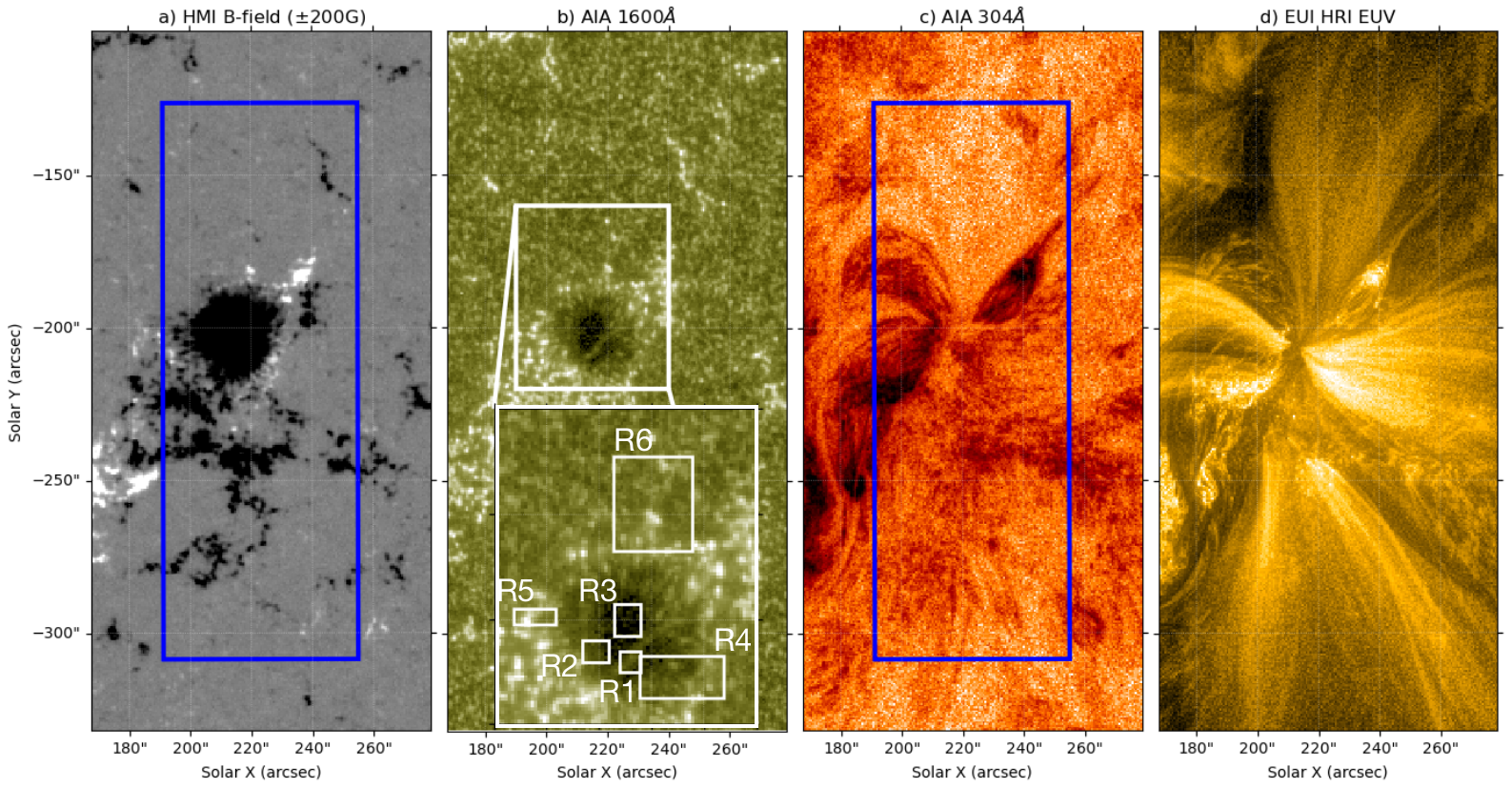}
    \caption{Active Region AR~13262 at $\sim$11:14:00~\ccref{UT} on 29~March~2023 as observed using SDO/HMI line-of-sight magnetogram (panel~a), SDO/AIA 1600~\AA\ (panel~b), SDO/AIA 304~\AA\ with reversed colour table (panel~c), and SolO EUI HRI-EUV (panel~d). The SolO EUI HRI-EUV image has been reprojected to the SDO line-of-sight to enable a direct comparison with the SDO images. The magnetogram has been saturated at $\pm$200~G, and the 304~\AA\ and HRI-EUV images have been processed using the Multiscale Gaussian Normalisation \citep[MGN;][]{Morgan:2014} technique to highlight different loop populations. The blue box (panels~a \& c) shows the field of view of the IRIS raster used in this analysis, and the labelled white boxes in the inset plot shown in panel~b correspond to the regions of interest described in Section~\ref{s:IRIS}.\\
    Alt text: Four colour images showing the target active region.}
    \label{fig:context}
\end{figure*}

On 29~March~2023, Active Region (AR) 13262 was the focus of the \emph{Solar Orbiter} observing plan \citep[SOOP; see, e.g.,][for details]{Zouganelis:2020} R\_SMALL\_HRES\_HCAD\_RS-burst. The aim of this campaign was to observe the active region with very high cadence observations using different remote sensing instruments onboard the \emph{Solar Orbiter} spacecraft. Since \emph{Solar Orbiter} was close to the Sun-Earth line at this point in its orbit \cref{(see Figure~\ref{fig:spacecraft_context})}, the campaign was also supported by Sun-observing spacecraft in orbit around Earth, including the IRIS and \emph{Solar Dynamics Observatory} \citep[SDO;][]{Pesnell:2012} spacecraft. At the time of the observing campaign, AR~13262 was a decaying active region with a strong leading negative polarity region, as shown in Figure~\ref{fig:context}a, which provides the line-of-sight magnetogram from the Helioseismic and Magnetic Imager \citep[HMI;][]{Scherrer:2012}. The sunspot also contained a clear lightbridge, as seen in Figure~\ref{fig:context}b, which shows the 1600~\AA\ passband observed by the Atmospheric Imaging Assembly \citep[AIA;][]{Lemen:2012}. Figure~\ref{fig:context}c shows the corresponding 304~\AA\ passband image from SDO/AIA, while Figure~\ref{fig:context}d shows the active region observed by EUI HRI-EUV in the 174~\AA\ passband (hereafter referred to as HRI-EUV), with the image here deprojected to match the observations from SDO. 

The HRI-EUV observations of AR~13262 on 29~March~2023 consist of 3,299 images taken in a period from 11:10:00~UT to 15:39:40~UT with a resolution of $0.492''$ per pixel. The images had a temporal cadence of 10~s from 11:10:00~UT until 12:40:00~UT, at which point the cadence dropped to 3~s until 14:40:00~UT, with the cadence then increasing to 10~s until the end of the observing run at 15:39:40~UT. The HRI-EUV data used here were downloaded from data release 6 of the EUI data archive hosted by the Royal Observatory of Belgium\footnote{\url{https://www.sidc.be/EUI/data/releases/202301_release_6.0/L2/2023/03/29/}}. As shown in blue in Figure~\ref{fig:context}a, c, the field of view of the IRIS raster is fully contained within the HRI-EUV field of view, with three distinct coronal loop populations also identifiable in the HRI-EUV observations emanating from the sunspot towards solar east (box R2), north (box R3), and west (box R1).

The IRIS observing campaign IRIS OBS:~3400107460 in support of this SOOP included a series of very large sparse 64-step rasters \cref{with 1'' steps} across AR~13262\cref{. In each case the rasters had a spatial resolution of 1'' and spectral resolution of 0.025~\AA\ (0.05~\AA) for the Si~IV lines (Mg~II) lines,} with a step cadence of 5.3~s and a raster cadence of 336~s, giving a total of 48 rasters that covered a time period of just under 4.5~hours. The IRIS calibrated level 2 data provided by \cref{the Lockheed Martin Solar \& Astrophysics Laboratory (LMSAL)} were used for this analysis, with the data already corrected for dark current, flat field, and geometric distortion \citep[see, e.g.,][for more details]{depontieu:2014}. The data were co-aligned with the SDO/AIA observations using the AIA 304~\AA\ passband and the 2796~\AA\ passband from the associated IRIS slitjaw images. The field of view of the IRIS raster is shown by the blue box in \cref{Figures~\ref{fig:spacecraft_context} and  \ref{fig:context}}, and can be seen to cover the strong magnetic flux concentration in the core of AR~13262 as well as quieter magnetic field regions to the north and south of the active region.

\section{Coronal wave identification}
\label{s:waves}

\begin{figure*}[!t]
    \centering
    \includegraphics[width=0.99\textwidth]{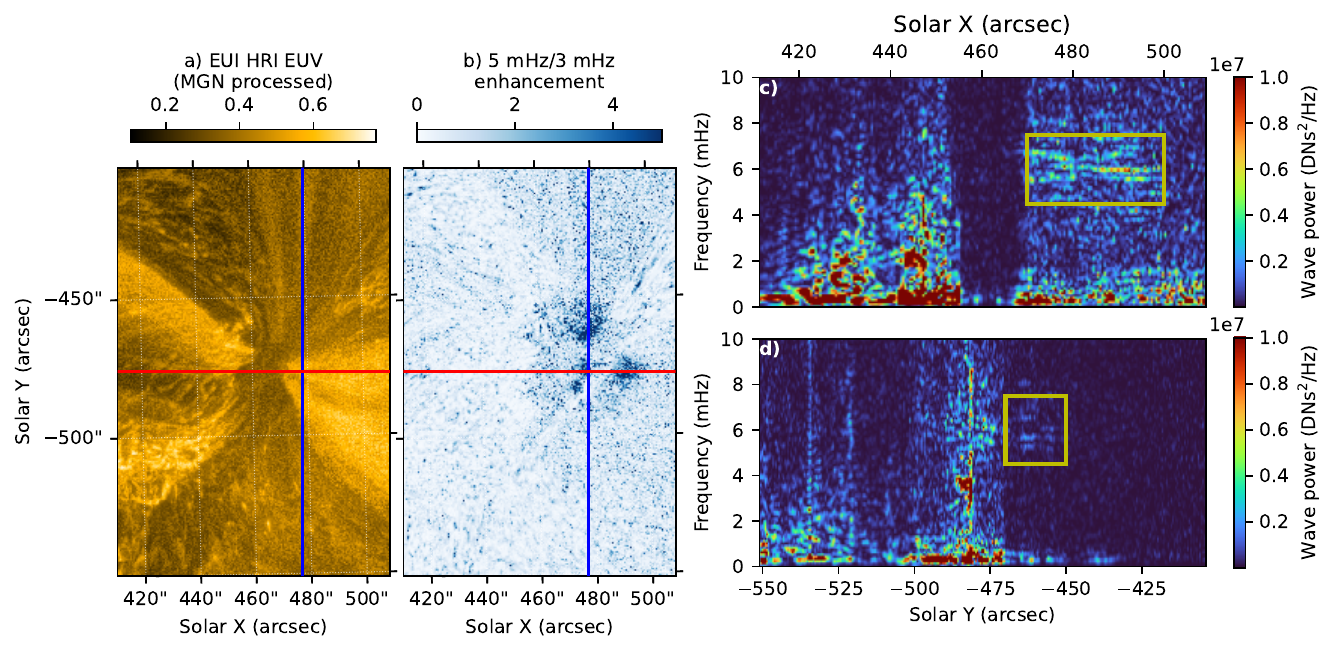}
    \caption{Wave-power analysis of intensity oscillations in observations from HRI-EUV. Panel~a shows a zoom-in on the different coronal loop populations emanating from the target sunspot, with panel~b showing the 5~mHz/3~mHz wave power enhancement over the same field-of-view. Panels~c \& d show the wave power across frequency along the red (panel~c) and blue (panel~d) lines shown in panels~a \& b. The yellow \ccref{box in panel~c highlights} enhanced power at a frequency of 5.5-6~mHz along the coronal loops emanating from the right-hand (western) side of the target sunspot\ccref{, with the yellow box in panel~d highlighting a much weaker signal in the loops emanating from the north of the target sunspot. These signals are consistent with} waves \ccref{having} a period of $\sim$3~mins propagating upwards along the coronal loop structure.\\
    Alt text: Four colour images showing the wave-power analysis of the target active region.}
    \label{fig:wave_power}
\end{figure*}

Three distinct loop populations originating from the sunspot and extending to the East, North, and West can be identified in the HRI-EUV observations of the target active region shown in Figure~\ref{fig:context}d. \cref{The footpoints of each loop population are shown by the white boxes labelled R1, R2, R3 in the inset plot shown in Figure~\ref{fig:context}b overplotted on} the AIA 1600~\AA\ observations. An additional three boxes were defined for the loop populations themselves, corresponding to the white boxes labelled R4, R5, R6 in Figure~\ref{fig:context}b. The HMI line-of-sight magnetogram in Figure~\ref{fig:context}a shows that the sunspot consisted of strongly negative magnetic field, while a lightbridge can be identified in the AIA 1600~\AA\ image (Figure~\ref{fig:context}b), separating the boxes for R2 \& R3 from the box for R1. It is \cref{also} interesting that none of the loop populations identified in the HRI-EUV image have corresponding loops in the AIA 304~\AA\ passband (Figure~\ref{fig:context}c). 

\subsection{\emph{Solar Orbiter}/EUI HRI-EUV observations}
\label{ss:hrieuv}

The much higher temporal and spatial resolution provided by EUI-HRI (3~s and $1''$, giving 284~km~pix$^{-1}$ at 0.39~au) compared to SDO/AIA (12~s and $0.6''$, giving 435~km~pix$^{-1}$ at 1~au) provides an opportunity to \cref{try and} identify \cref{any evidence of} compressible perturbations associated with MHD waves propagating along the defined coronal \cref{loops} shown here. In particular, these observations offer \cref{an} opportunity to \cref{try and} characterise the lack or excess of acoustic wave power propagating from the photosphere and chromosphere into the solar corona by examining the ratio of wave frequencies detected in the different loop populations. \cref{This approach is similar to} previous work by \citet{Murabito:2021} \cref{who} identified regions where the acoustic power is dissipated below the corona at chromospheric heights, where the plasma fractionation could result in a FIP bias. 

To do this analysis, the entire field-of-view of the EUI HRI-EUV datacube was first co-aligned across the whole observing period using the tr\_get\_disp.pro routine provided as part of the SolarSoftWare \citep[SSW;][]{Freeland:1998} library. Next, a field-of-view of interest was chosen to match the field-of-view of the IRIS raster, with this region extracted from the co-aligned datacube, ensuring no missing data due to offsets in image alignment at different times. The resulting zoomed-in datacube was then analysed to determine the wave power in each pixel following the approach previously taken for SDO/AIA observations by \citet{Murabito:2021}. 

\begin{figure*}[!t]
    \centering
    \includegraphics[width=0.99\textwidth]{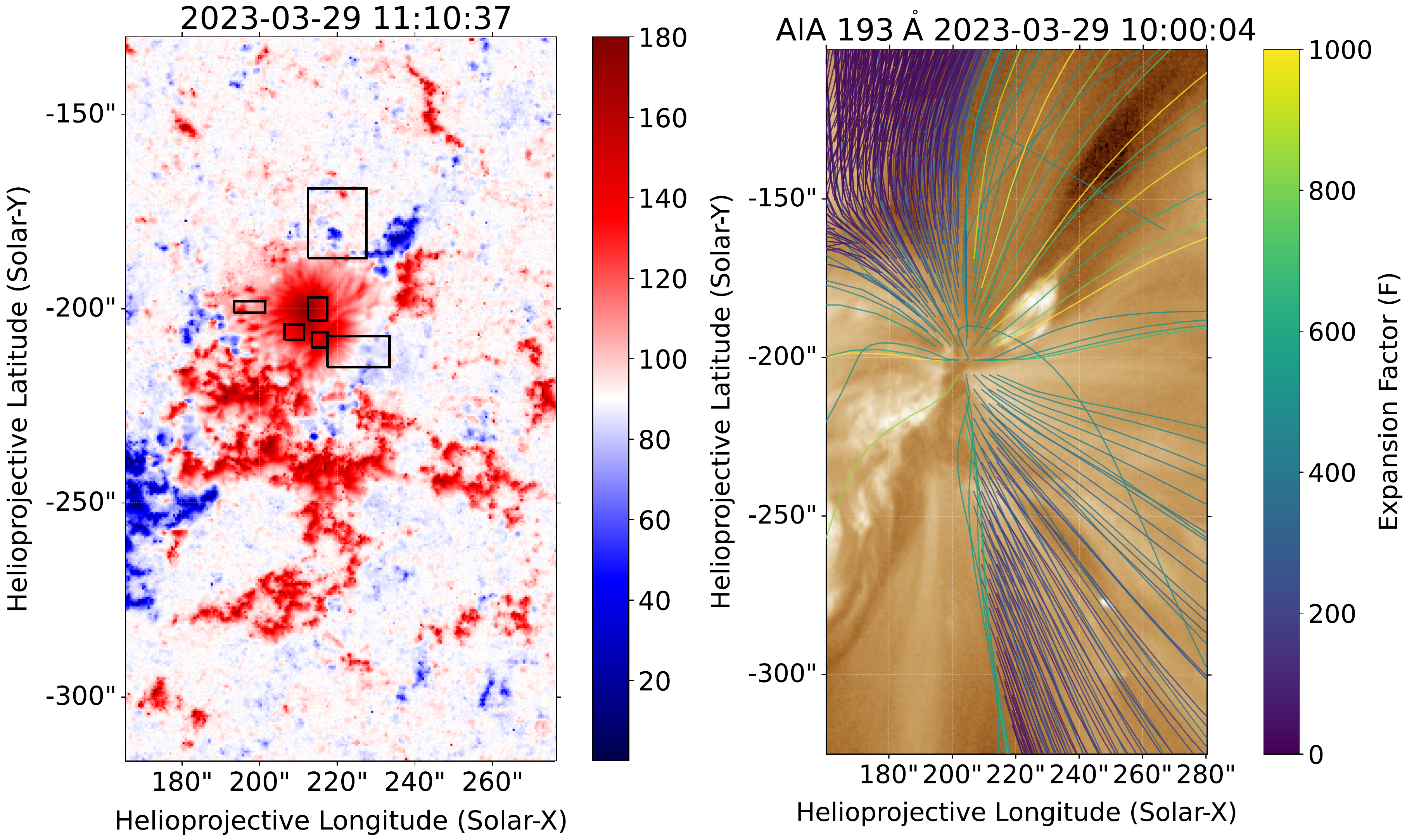}
    \caption{The inclination of the magnetic field from AR 13262 measured using SDO/HMI (left) and magnetic field lines modelled using a Potential Field Source Surface (PFSS) extrapolation (right).\\
    Alt text: Two colour images showing the modelled magnetic field.}
    \label{fig:bfield}
\end{figure*}

The results of the wave power analysis of intensity oscillations are shown in Figure~\ref{fig:wave_power}, with the first EUI HRI-EUV image in the sequence \citep[here processed using the Multiscale Gaussian Normalisation Technique, MGN, of][]{Morgan:2014} shown in panel~a for context. Panel~b shows the ratio of the derived 5~mHz signal to the derived 3~mHz power. \cref{There is a clear} increase in this ratio in the western loop population, corresponding to boxes R1 and R4 in Figure~\ref{fig:context}, \cref{suggesting an amplification of the amplitude of the MHD waves while propagating to the corona} in this loop population. \ccref{Figure~\ref{fig:wave_power}b also appears to show a comparable increase in this ratio in the northern loop population, corresponding to boxes R3 \& R6 in Figure~\ref{fig:context}.} \cref{In addition, we also note that the power is structured in a number of modes in the 5~mHz frequency range. Generally, it is expected that a broad peak around 3~mHz dominates the oscillations in the photosphere, as the 3~mHz waves are a signature of p-mode waves from the solar interior which dominate in the photosphere. As these magneto-acoustic waves propagate along magnetic field lines outward from the solar interior into the solar atmosphere, the observed dominant frequency shifts toward 5~mHz due to the atmospheric cutoff. In addition to magneto-acoustic waves resulting from the conversion of p-modes, additional distinct modes in the 5~mHz range and above have also recently been identified and interpreted as resonant modes of the magnetic structure \citep[see e.g.,][and references therein]{Berretti:2025}. The 5~mHz / 3~mHz ratio allows us to easily identify regions where these modes are enhanced. The amplification map in Figure~\ref{fig:wave_power}b clearly shows an asymmetry in the pattern, with additional wave modes in the 5~mHz range being present on the right-hand side \ccref{and north} of the active region. This suggests that on the left side resonant modes either do not occur or they are dissipated at lower heights in the atmosphere and do not reach the corona.} Interestingly, a clear absence of signal can be seen in the eastern loop population, corresponding to boxes R2 and R5 in Figure~\ref{fig:context}, \cref{consistent with photospheric} waves in this location \cref{having} been dissipated at lower heights and \cref{therefore not reaching} the solar corona. \cref{It should be noted that changes in the 5~mHz / 3~mHz ratio could be the result of an increase in the 5~mHz power, a decrease in the 3~mHz power, or a combination of both, so the broader context must be considered when intrepreting this ratio. However, it is important to note that the 5 mHz range shows a series of distinct power features, and the observations presented here} are comparable to the observations of the very large sunspot in AR12546 observed on 20~May~2016 as described by \citet{Stangalini:2021,Baker:2021b} and \citet{Murabito:2021}\cref{, suggesting that interpreting this excess of power as a signature of enhanced wave power in the corona is appropriate in this case.}

To examine this behaviour in more detail, a cut was taken through the datacube of derived wave power along the red line shown in Figure~\ref{fig:wave_power}a, b to produce the plot shown in Figure~\ref{fig:wave_power}c. The yellow box here highlights \ccref{clear evidence of} enhanced power at a frequency of 5.5-6~mHz along the loop population emanating from the right hand (western) side of the sunspot. This enhanced signal \cref{can be interpreted as being} consistent with waves with a period of $\sim$3~mins propagating upwards along the coronal loop structure. In contrast, the left hand (eastern) side of the image, shows increased wave power across a range of frequencies up to $\sim$5~mHz, \cref{suggestive of} waves with a period of greater than 3~mins \cref{being observed}. 

By way of comparison, the cut along the vertical blue line in Figure~\ref{fig:wave_power}a, b is shown in panel~d. Here \ccref{the yellow box shows a very slight increase in wave power at a frequency of 5.5-6~mHz similar to that shown in panel~c, but the signal is much weaker and only visible over a much shorter distance. As with panel~c, increased wave power across a range of frequencies can be seen to the south of the active region, again consistent with the observation of waves with higher periods.}

\subsection{Magnetic field extrapolation}
\label{ss:pfss}

To quantify the structure of the magnetic field of the observed active region, we extrapolated the photospheric magnetic field using a Potential Field Source Surface (PFSS) extrapolation obtained via the Python pfsspy package \citep{Stansby:2020}. The extrapolation is shown in the right-hand panel of Figure~\ref{fig:bfield}, with the field lines shown here coloured by expansion factor \cref{f(R) taken at the source surface} following the colour guide given in the legend. \cref{The extrapolation used here has 50 grid points in the radial coordinate ($\rho = ln(r)$) and a source surface height of 2.5~R$_{\odot}$. Magnetic field lines are classified as open if they reach the source surface height and closed if they return to the photosphere at both footpoints. These extrapolations were produced for each region of interest (ROI) defined by the six black boxes in the left panel of Figure~\ref{fig:bfield}. The resulting open field lines, coloured by expansion factor, are shown in the right panel of Figure~\ref{fig:bfield}. Each ROI was sampled using a uniform 50 × 50 grid of photospheric seed points spanning the box.} Using this approach, it was possible to estimate both the expansion factor and the fraction of open field of the associated magnetic field in each of the different regions of interest defined in Figure~\ref{fig:context}. The expansion factor describes the expansion of the magnetic field with height, and is defined as,
\begin{equation}
    f(R) = \frac{R_{\odot}^2}{R^2}\frac{B(R_{\odot})}{B(R)},
\end{equation}
where $R$ is the radial distance from the Sun centre, $R_{\odot}$ is the solar radius, and $B(R_{\odot})$ and $B(R)$ are the magnetic field strength at $R_{\odot}$ and $R$ \citep[cf.][for a more detailed discussion]{Baker:2023}. \cref{The mean expansion factor was then taken as the average expansion factor of all the open field lines from the PFSS extrapolation in each ROI. The fraction of open field is defined as the ratio of the number of open field lines to the total number of field lines traced from the seed points in the ROI.} The results of this analysis are shown in Table~\ref{tbl:bfield}. It is clear that the magnetic loops corresponding to the western (regions R1 \& R4) and northern (regions R3 \& R6) loop populations have lower expansion factors, corresponding to a \cref{higher open magnetic field fraction}. In contrast, the eastern (regions R2 \& R5) loop population has a higher expansion factor and \cref{a lower open magnetic field fraction}, with no open magnetic field in region R5. 

\begin{table}
\caption{Measured magnetic field expansion factors}
\label{tbl:bfield}
\begin{tabular}{cccc}
\hline
  & Mean Inclination & Mean Expansion & \cref{Open field} \\
Region  & (degrees) & (R$_{ss}$ = 2.5R$_\odot$) & \cref{fraction} \\
\hline
 R1 & 145.5 & 478 & \cref{1} \\
 R2 & 142.9 & 1171 & \cref{0.07} \\
 R3 & 154.5 & 476 & \cref{1} \\
 R4 & 98.8 & 418 & \cref{0.53} \\
 R5 & 111.7 & \dots & \cref{0} \\
 R6 & 91.0 & 606 & \cref{0.48} \\
\hline
\end{tabular}
\end{table}

A region with a low magnetic field expansion factor and a higher \cref{open magnetic field fraction} is consistent with concentrated open magnetic field extending from the identified region on the photosphere into the outer corona towards the source surface. This is the behaviour observed for the western and northern loop populations emanating from the sunspot, and is in line with the magnetic field being able to channel waves from the solar interior to higher solar heights before any decoupling of the wave modes. In contrast, the eastern loop population has a higher expansion factor with a lower \cref{open magnetic field fraction}, suggesting that this loop population expands more rapidly lower down and has much more closed magnetic field. This \ccref{large-scale magnetic field} configuration suggests a slower increase of the Alfv\'{e}n speed with height\ccref{, with the caveat that the Alfv\'{e}n speed does also depend on the plasma density. While the large-scale magnetic field configuration identified here could} potentially \ccref{enable} mode conversion of any waves lower down in the solar atmosphere where the field expands rapidly\ccref{, this mode conversion would also be strongly affected by variations in plasma density as well as the structure of the atmosphere. However, a full examination of these different parameters and their effect on mode conversion of waves is beyond the scope of this study.}

However, the PFSS extrapolation of the magnetic field used here best describes the large-scale magnetic field out to a source surface of 2.5~R$_{\odot}$, whereas any mode conversion of waves being examined here should occur low down in the solar atmosphere between the chromosphere and corona, a region not necessarily suited to analysis using a global PFSS extrapolation. To better investigate the magnetic field in this region, we examined the inclination of the vector magnetic field observed using SDO/HMI. \cref{The inclination angle was taken from the disambiguated HMI SHARP vector magnetogram (shown in the left panel of Figure~\ref{fig:bfield}), where the inclination is defined relative to the line of sight (0–180 degrees). The mean inclination angle was then calculated by taking the average inclination angle over all the pixels within each ROI.} This is shown in the left-hand panel of Figure~\ref{fig:bfield}, with the boxes indicating the individual regions of interest also plotted as in Figure~\ref{fig:context}b, while the mean values of the inclination angle in each region of interest are listed in Table~\ref{tbl:bfield} for comparison. 

For regions R1, R2, \& R3 in the core of the sunspot, all three regions have high inclination angles, indicating almost vertical magnetic field emanating from the sunspot. However, region R2, associated with the eastern loop population, has the lowest inclination angle \cref{and lowest open magnetic field fraction} of these three regions, while the open field identified by the PFSS as being contained within regions R1 \& R3 is compatible with the higher inclination angles observed for both regions. In the outer part of the active region, region R5 corresponding to the eastern loop population, has the highest inclination angle, but the lowest \cref{open magnetic field fraction}. In contrast, the western and northern loop populations have inclination angles closer to 90$^\circ$, but a higher \cref{open magnetic field fraction}, in line with the increased quiet Sun magnetic field contribution to the HMI inclination angle measurement.

\section{IRIS Spectroscopic Analysis}
\label{s:IRIS}

\begin{figure*}[!t]
    \centering
    \includegraphics[width=0.99\textwidth]{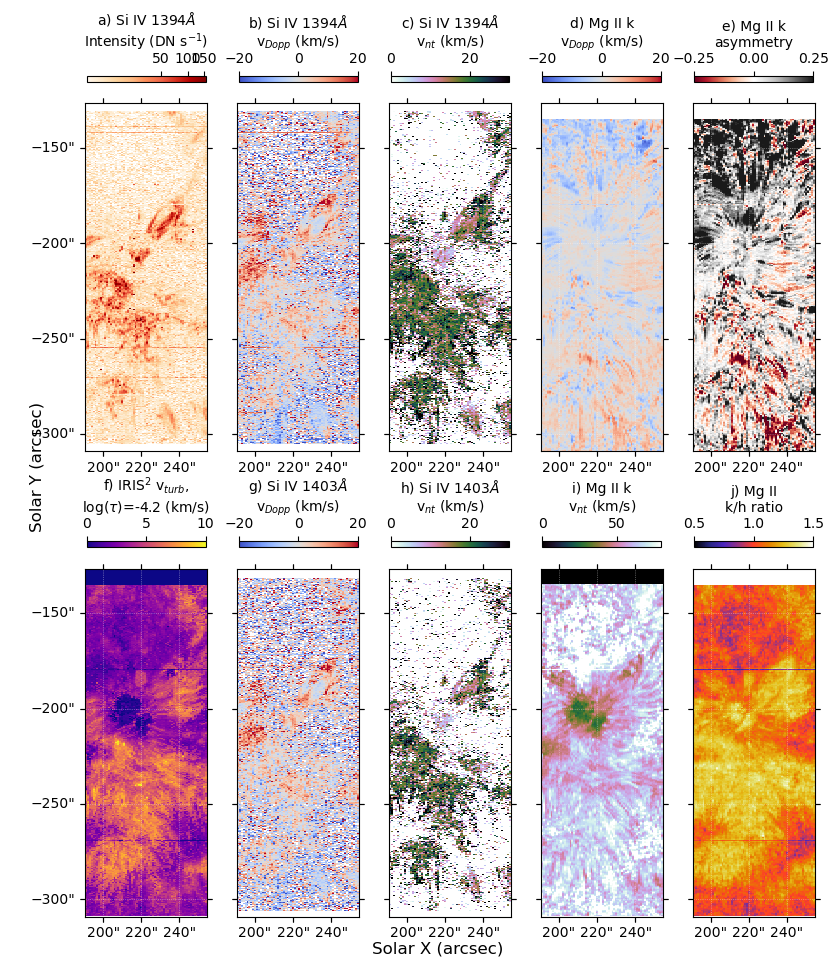}
    \caption{Active Region AR~13262 at $\sim$11:14:00\ccref{~UT} on 29~March~2023 as observed using IRIS. The top row shows the Si~IV~1394~\AA\ fitted intensity (panel~a), Si~IV~1394~\AA\ Doppler velocity (panel~b), Si~IV~1394~\AA\ nonthermal velocity (panel~c), Mg~II~k Doppler velocity (panel~\cref{d}), and Mg~II~k red-blue asymmetry (panel~\cref{e}). The bottom row shows the IRIS$^{2}$ microturbulence velocity at optical depth log($\tau) = -4.2$ (panel~\cref{f}), Si~IV~1403~\AA\ Doppler velocity (panel~\cref{g}), Si~IV~1403~\AA\ nonthermal velocity (panel~\cref{h}), Mg~II~k nonthermal velocity (panel~\cref{i}), and Mg~II k/h ratio (panel~\cref{j}).\\
    Alt text: \cref{Ten} colour images showing the properties of the active region derived from IRIS observations.}
    \label{fig:iris_context}
\end{figure*}

With the modelled and observed structure of the magnetic field matching the observations of coronal waves from EUI HRI-EUV, the next step was to try and identify signatures of the waves in the interface region using IRIS following the approach of \citet{Long:2024}. Observations and analysis of waves using IRIS data is an active area of research \citep[cf. the review by][]{depontieu:2021}, and there are numerous potential signatures associated with waves propagating through and mode converting in the interface region that could be identified using different IRIS diagnostics. Here, we \cref{use the microturbulence} diagnostics previously used by \cref{\citet{Testa:2023} and} \citet{Long:2024}, but \cref{combine them} with a quartile analysis of the Mg~II h \& k lines \cref{\citep[see, e.g.,][for more details]{Power:2026}}, deriving these diagnostics for each of the 48 IRIS rasters of AR~13262 in support of the SOOP. 

\subsection{IRIS Observations}
\label{ss:iris_obs}

Both of the Si~IV lines observed by IRIS at 1394~\AA\ and 1403~\AA\ were fitted using single Gaussians \cref{\cite[cf.][]{Power:2026}}, enabling the derivation of the intensity, Doppler velocity, and nonthermal velocity (see Figure~\ref{fig:iris_context}a-c, \cref{g, h}). 
To enable a direct comparison with the fitted Si~IV lines,
the Mg~II~h \& k lines were analysed using a non-parametric quartile approach similar to that previously used by \citet{Kerr:2015} \cref{and \citet{Power:2026}}. This approach makes no assumption about the shape of the corresponding spectral line, instead using normalised cumulative distribution functions of intensity vs.\ wavelength for each line and estimating the 25\% (Q$_1$), 50\% (Q$_2$), and 75\% (Q$_3$) quartiles. These quartiles can then be used to estimate the Doppler velocity (Figure~\ref{fig:iris_context}\cref{d}), line width (and hence nonthermal velocity; Figure~\ref{fig:iris_context}\cref{i}), and line asymmetry\ccref{, providing an insight into the dominance of upward vs.\ downward flows within a pixel \citep[cf.][]{Kerr:2015,Svestka:1976}} (Figure~\ref{fig:iris_context}\cref{e}). The total intensity of the k and h lines was also used to estimate the k/h ratio as a proxy for the opacity of the plasma \citep[Figure~\ref{fig:iris_context}\cref{j}, cf.][]{Harra:2014}. It should be noted that as the quartile approach does not make any assumptions about the inherent shape of the spectral line, pixels with lower signal (such as outside the active region) tend to return higher line widths.

The IRIS$^2$ inversion database of \citet{Sainzdalda:2019} was used to derive the microturbulence velocity (v$_{turb}$) at an optical depth log($\tau) \sim -4.2$ \citep{Testa:2023}. The IRIS$^2$ inversion database combines representative spectra from several spectral lines observed by IRIS with machine learning accelerated inversion using the Stockholm inversion Code \citep[STiC;][]{delacruz:2019} and matches observed spectra against this representative database to provide estimates of microturbulence velocity (v$_{turb}$), line-of-sight velocity (v$_{LOS}$), electron density (n$_{e}$), and temperature (T) with optical depth and therefore approximate height for each pixel in the IRIS raster. However, both \citet{Testa:2023} and \citet{Long:2024} have found no clear signatures of any relationship between increased coronal abundances and any of these parameters other than the microturbulence velocity v$_{turb}$ (which estimates unresolved physical processes such as waves, flows, jets etc.), so it was the only property considered here.

\begin{figure*}[!t]
    \centering
    \includegraphics[width=0.85\textwidth]{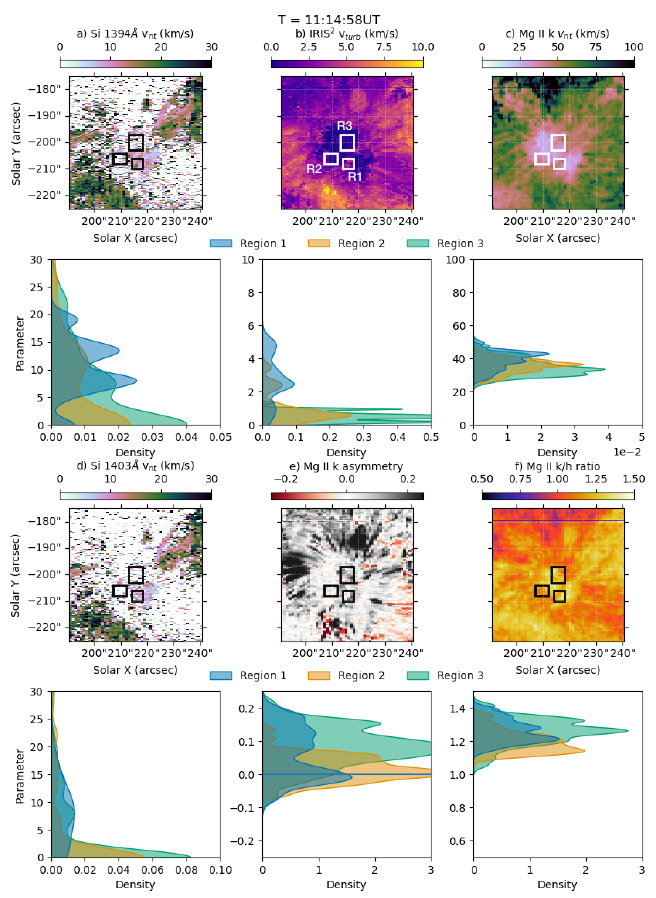}
    \caption{Different plasma properties of AR~13262 derived using IRIS and associated kernel density estimator (KDE) plots of regions of interest. Top two rows show the images and corresponding KDE plots of the 3 regions of interest within the sunspot (R1, R2, R3 as shown in Figure~\ref{fig:context} and panel~b) for the Si~IV~1394~\AA\ nonthermal velocity (column~a), the IRIS$^{2}$ microturbulence velocity at log($\tau)=-4.2$ (column~b), and the Mg~II nonthermal velocity (column~\cref{c}). The bottom two rows show the images and corresponding KDE plots for the Si~IV~1403~\AA\ nonthermal velocity (column~\cref{d}), the Mg~II k asymmetry (column~\cref{e}), and the Mg~II k/h ratio (column~\cref{f}). An animated version of this figure showing the temporal evolution of the different diagnostics for each raster in the sequence is available as movie\_1.mp4.\\
    Alt text: \cref{Six} colour images and \cref{six} colour kernel density estimator plots showing the statistical properties of the target active region.}
    \label{fig:IRIS_KDE_evol}
\end{figure*}

Figure~\ref{fig:iris_context} shows each of the derived IRIS diagnostics for the IRIS raster taken at 11:14:00~UT. Note that as both the Si~IV~1394~\AA\ and Si~IV~1403~\AA\ intensity images were comparable, only the Si~IV~1394~\AA\ intensity image is shown here for brevity (panel~a). Similarly, the Mg~II h \& k lines show comparable behaviour, so only the Mg~II~k line properties are shown here. The intensities of both Si~IV lines are comparable to the SDO/AIA 304~\AA\ images shown in Figure~\ref{fig:context}c, with the coronal loop populations not easily identifiable. The Doppler velocities of both Si~IV lines (panels~b \& \cref{g}) show quite low Doppler velocities in and around the active region, with the values once again comparable between both Si~IV lines. Similar behaviour can be observed for the Mg~II~k Doppler velocity in panel~\cref{d}.
However, \ccref{while the values above the sunspot are quite low,} there is evidence of increased nonthermal velocity in the active region core \ccref{to the south of the sunspot} seen in both Si~IV lines (panels~c \& \cref{h}), and indeed in the Mg~II~k line (panel~\cref{i}). \ccref{Again, despite the very low values observed above the sunspot itself, t}here is also evidence of increased microturbulence velocity in the active region core, as well as in the location of the western loop population. 
The \ccref{region above the sunspot shows a slight positive} asymmetry of the Mg~II~k line (panel~\cref{e})\ccref{, but} shows mostly \ccref{negative values to the south of the sunspot} in the core of the active region, suggesting \ccref{a slight dominance of} outflowing \ccref{vs.\ inflowing} plasma \ccref{in this location}. Finally, the Mg~II k/h ratio (providing a proxy of opacity; panel~\cref{j}) shows significant variability across the field of view, with sharp gradients noticeable across the lightbridge in the core of the sunspot in particular.

\subsection{Kernel Density Estimator analysis }
\label{ss:IRIS_kde}

To better understand the evolution of the different plasma parameters in each of the regions of interest contained within the sunspot (i.e., R1, R2, R3) as defined in Figure~\ref{fig:context}b we followed the lead of \citet{Long:2024} \cref{and \citet{Power:2026}} and examined the distribution of pixel values using a Kernel Density Estimator (KDE) approach. The resulting plots are shown in Figure~\ref{fig:IRIS_KDE_evol} for the IRIS raster beginning at 11:14:58~UT. These plots enabled a direct comparison to be made between the pixel values in the different regions of interest for each raster, with the temporal evolution of the KDE plots shown in movie\_1.mp4 attached to Figure~\ref{fig:IRIS_KDE_evol}.

It is clear from Figure~\ref{fig:IRIS_KDE_evol} that there are some interesting differences in the KDE distributions for the derived variables between the regions of interest in the sunspot. For example, compatible with the images shown in the top row of Figure~\ref{fig:IRIS_KDE_evol}, the nonthermal velocity for both Si IV 1394~\AA\ and Si IV 1403~\AA\ is strongly peaked at 0. The blue region in the KDE distributions shown in Figure~\ref{fig:IRIS_KDE_evol} (corresponding to the footpoint of the western loop population R1) has three distinct peaks in nonthermal velocity at $\sim$8, 14, \& 19~km~s$^{-1}$ in the Si IV 1394~\AA\ line, while the Si IV 1403~\AA\ line has a broad distribution peaking at $\sim$9~km~s$^{-1}$. This suggests evidence of increased unresolved wave activity in R1 \citep[in line with the suggestions of][]{Martinez-Sykora:2023}. The Mg~II~k nonthermal velocity is strongly peaked between \cref{20-50}~km~s$^{-1}$ in each of the three regions, but \cref{with generally higher values in R1 than either R2 or R3.}. It should be noted that the very high values of nonthermal velocity \cref{greater than $\sim$60~km/s observed outside the sunspot in panel~c here} are most likely due to the quartile approach used to estimate the line width. As the line intensity decreases, the distance between the 25th and 75th percentile \cref{can also increase}, giving a larger estimated line width.

Interestingly, given the previous work by both \citet{Testa:2023} and \citet{Long:2024}, the measured IRIS$^2$ microturbulence velocity distributions in the different regions of interest defined within the sunspot have quite low values, reaching a maximum of $\sim$6~km~s$^{-1}$ regardless of location. However, the western loop footpoint in the sunspot (R1, blue) \cref{has clear peaks at $\sim$3~km~s$^{-1}$ and $\sim$5~km~s$^{-1}$}, while the eastern (R2, orange) and northern (R3, green) loop footpoints show very strong peaks at $\sim$1~km~s$^{-1}$. 


All three of the regions \cref{(R1, R2, R3)} have strongly positive distributions in the Mg~II~k asymmetry, although region R1 does peak at a \cref{negative} value, suggesting \ccref{a slightly} weaker \ccref{dominance of} plasma upflows and wave signatures in region R1 corresponding to the western loop footpoint \ccref{compared to the other footpoints}. Finally, there are distinct differences between the k/h ratio values in the different regions, with region R2 peaking close to \ccref{1.1}, region R3 peaking close to \cref{1.3}, while region R1 \cref{peaks close to $\sim1.2$.}

As shown in the movie associated with Figure~\ref{fig:IRIS_KDE_evol}, the distributions in the KDEs of the IRIS parameters remain broadly consistent throughout the duration of the raster sequence. This indicates that the behaviour identified in the chosen regions of interest outlined above corresponds to relatively stable, long-lived rather than transient phenomena.  

\section{Discussion and Conclusions}\label{s:disc}

The identification and characterisation of waves and oscillations in the solar corona continues to be an area of active and ongoing research, with significant limitations imposed both by the cadence of observations used to identify and analyse these features, and by the available diagnostics. Fortunately, the temporal resolution of coronal instruments such as EUI HRI-EUV is starting to enable a connection to be made with photospheric waves observable using ground-based instruments such as the Interferometric Bidirectional Spectrometer \citep[IBIS;][]{Cavallini:2006,Reardon:2008} and the Rapid Oscillations of the Solar Atmosphere \citep[ROSA;][]{Jess:2010}. However, identifying these waves in the interface region between the photosphere/chromosphere and corona where changes in the properties of the solar plasma and magnetic field could enable mode conversion of the photospheric waves continues to be difficult, particularly using spectroscopic observations.

Here we used very high cadence observations from EUI HRI-EUV to identify signatures of waves in selected loop populations emanating from a sunspot. Three loop populations were identified emanating from the sunspot, with each one exhibiting distinct wave and associated spectroscopic signatures. As discussed in Section~\ref{s:waves}, the loop population on the eastern side of the sunspot contained mostly closed field, and formed a closed loop with the opposite polarity field contained within the observed active region. In contrast, the loop population on the western \ccref{and northern sides} of the sunspot contained mostly open field. Using an FFT-based spectral analysis of the EUI HRI-EUV observations, a significant excess of acoustic flux (i.e., waves with an enhanced power at a frequency of 5.5-6~mHz) was identified in the western (open field) loop population, with a clear absence of comparable signature observed for the eastern (closed field) loop population. A loop population emanating from the northern side of the sunspot was also studied, \ccref{displaying} comparable magnetic field properties to the western (open field) loop population \ccref{and weak enhancement in wave power in the 5.5-6~mHz range in the corona.} 

A series of IRIS spectra of the sunspot were used to determine any associated spectroscopic signatures associated with these observed waves. As described in Section~\ref{s:IRIS}, the closed field loop population emanating from the eastern side of the sunspot exhibited no distinct spectral signatures, with broad distributions of nonthermal velocity in the Si~IV 1394 \& 1403~\AA\ lines peaking close to 0~km/s \cref{while the Mg~II~k line nonthermal velocity distribution was observed to be strongly peaked at 20-50~km~s$^{-1}$}. The IRIS$^{2}$ microturbulence velocity was also quite low here\cref{, with values $<6$~km~s$^{-1}$}.
This is compatible with the \cref{generally positive} Mg~II~k aysmmetry measurement, which could indicate \ccref{dominance of upflowing vs.\ downflowing} plasma \ccref{within the individual pixels}\cref{, and the} Mg~II k/h ratio in this location \cref{which was} quite broad, but \cref{peaked} close to \cref{1.2}. All of these observations agree with very low levels of observable wave activity \citep[cf.][]{Martinez-Sykora:2023}. In contrast the open field loop population, corresponding to the western side of the sunspot exhibited bursty nonthermal velocity, enhanced microturbulence velocity, 
\ccref{a slight dominance of upflows over downflows within the individual pixels}, and a bimodal k/h ratio distribution. This can be reconciled with waves originating in the sunspot and propagating upwards into the corona, with the variation in k/h ratio suggesting changing plasma opacity in this location, potentially as a result of changing plasma density, which could have affected wave propagation. The northern loop population was found to have low measured values of nonthermal velocity and microturbulence velocity comparable to the eastern (closed field) loop population, but 
\ccref{increased dominance of plasma upflows over downflows within the individual pixels}, with a much narrower distribution of k/h ratio values and very weak   wave signatures in the EUI observations. 

Taken together, this combination of imaging and spectroscopic observations is \ccref{consistent} with propagation of waves from the solar interior along open magnetic field into the solar corona\ccref{. Analysis of the data shows evidence of an increase in the 5~mHz / 3~mHz ratio in the corona coincident with signatures of wave behaviour in the chromosphere/transition region. This is interpreted in this case as evidence of wave propagation from the lower atmosphere into the corona, with \citet{Baker:2026,vandoor:2020} previously noting that dissipative processes and mode coupling are more likely to be associated with higher frequency waves such as those seen here. However, it is important to note that there are other potential reasons for this observed enhancement in the 5~mHz / 3~mHz ratio, including an increase (decrease) in the 5~mHz (3~mHz) power, or even a combination of both. Complicating this interpretation, the very high cadence coronal observations from EUI HRI-EUV are not matched by comparably high cadence observations from IRIS, making it difficult to} 
identify any signatures of waves 
in closed magnetic field loops. As proposed by the ponderomotive force model \citep[cf.][]{Laming:2004,Laming:2009,Laming:2012,Laming:2015,Laming:2017}, \cref{open magnetic field should have a low FIP bias, whereas} waves propagating within closed magnetic field loops should induce a ponderomotive force at the footpoints which can fractionate the plasma, producing plasma with a high FIP bias. \cref{These loop populations with distinct wave behaviours should therefore produce observable variations in FIP bias.}

\cref{Unfortunately}, it was not possible to obtain \cref{direct} measurements \cref{of FIP bias} in this case. Although \emph{Hinode}/EIS was observing this region at the same time as the observations presented here, the data suffer from very low signal-to-noise, even with averaging of pixels to try and increase the useable signal. However, the regions of the sunspot and the associated loop populations described here are quite common to other active regions, enabling some general conclusions to be made regarding the relationship between the IRIS results and typical FIP bias values. As an example, the 2016~May~20 sunspot studied in detail by \citet{Stangalini:2021,Baker:2021b,Murabito:2021,Murabito:2024} contains three loop populations comparable to those identified here, namely closed loops within the active region core, fan loops, and open field. Previous work by \citet{Baker:2021b} found FIP bias values of 1 in the open field, with those open field regions comparable to region R3 identified here. Similarly, they found FIP bias values of $\sim$3--4 in the active region core (matching their ``blue dots'' and our region R2) and FIP bias values of $\sim$1--2 in the fan loops (comparable to our region R1). Assuming these reasonable values of FIP bias are comparable for similar loop populations, we can see distinct differences in the Mg~II~k/h ratio in particular between the different regions; region R3 with the open field peaks at a high value of $\sim$1.\cref{3}, region R2 with the active region core loops peaks at a low value of $\sim$1.\cref{1}, while region R1 with the fan loops has a bimodal distribution peaking at $\sim$1.\cref{2} and 1.\cref{3}. It is not clear whether the observations from region R1 are due to a superposition of behaviour resulting from variations in \ccref{properties of the plasma (such as e.g., opacity, plasma-$\beta$, or Alfv\'{e}n speed) in} the lower chromosphere \citep[cf.][]{To:2024}; this will require further investigation.

The observations described here are quite interesting and offer several avenues for further investigation of the evolution of waves into and through the solar interface region. \ccref{Recent work by \citet{To:2026} suggests that variations in elemental abundance itself can affect the plasma properties of loops and hence how and where waves reflect and refract at the interface region, behaviour which may be possible to diagnose using e.g., the} variations in opacity suggested by the Mg~II k/h ratio \ccref{as shown here}. As the location of reflection and refraction changes, this could affect the resonance of the associated waves and thus the degree of ponderomotive force induced on the ambient plasma. However, the data described here is possibly not ideal for a full investigation of this behaviour, with a temporal cadence of $\sim$5.5~minutes per IRIS raster. Instead, spectroscopic data with a cadence closer to the period of waves within coronal loops, possibly obtained via sit-and-stare observations, could provide a unique insight into the effect of \ccref{local variations in} plasma \ccref{properties such as Alfv\'{e}n speed and plasma-$\beta$} on the wave behaviour. A full understanding of the phenomenon also requires modelling of predicted observables and behaviour, potentially using magnetohydrodynamic codes such as RADYN or HYDRAD. \ccref{Combining this with an examination of the structure of the magnetic field could also provide an insight into any possible mode conversion of waves, and} we intend to follow this up in subsequent work.

The results described here highlight the ability of joint imaging and spectroscopic observations to identify and characterise \ccref{high frequency wave enhancement in} the solar atmosphere, with implications for our understanding of how mass and energy evolve from the Sun into the heliosphere. This work also underlines the importance of contemporaneous spectroscopic observations of different regions of the solar atmosphere as provided by joint observing campaigns such as the Solar Orbiter Observing Plans, which enable the combination of Solar Orbiter observations with observations from \emph{Hinode}/EIS and IRIS \citep[cf.][]{Yardley:2023}.

%
\begin{ack}
IRIS is a NASA small explorer mission developed and operated by LMSAL with mission operations executed at NASA Ames Research Center and major contributions to downlink communications funded by ESA and the Norwegian Space Centre.
Solar Orbiter is a space mission of international collaboration between ESA and NASA, operated by ESA. The EUI instrument was built by CSL, IAS, MPS, MSSL/UCL, PMOD/WRC, ROB, LCF/IO with funding from the Belgian Federal Science Policy Office (BELSPO/PRODEX PEA C4000134088); the Centre National d’Etudes Spatiales (CNES); the UK Space Agency (UKSA); the Bundesministerium für Wirtschaft und Energie (BMWi) through the Deutsches Zentrum für Luft- und Raumfahrt (DLR); and the Swiss Space Office (SSO).
\end{ack}

\section*{Author Contributions}
DML conceived the study, carried out the data analysis with help from DB and ASHT, and drafted the manuscript. MS performed the wavelet analysis of the EUI data. SLY performed the magnetic field extrapolation. All authors read and approved the manuscript.

\section*{Funding}
\ccref{D.M.L. acknowledges Research Ireland Frontiers for the Future Program 24/FFP/12537. D.B. acknowledges support from the Science and Technology Facilities Council (STFC) through award UKR15118, ``Long-term studies of active regions and their eruptive phenomena''.} S.L.Y. is grateful to the Science Technology and Facilities Council for the award of an Ernest Rutherford Fellowship (ST/X003787/1). A.S.H.T. acknowledges support through the European Space Agency (ESA) Research Fellowship Programme in Space Science.

\section*{Data Availability}
AIA data courtesy of NASA/SDO and the AIA, EVE, and HMI science teams. IRIS data courtesy of the IRIS instrument team.

%


\bibliographystyle{aa}
\bibliography{bibliography} 

\end{document}